\documentclass
[superscriptaddress,secnumarabic,amssymb,amsmath,nobibnotes,aps,prd,showkeys,showpacs,twocolumn,nofootinbib]{revtex4}%
\usepackage{bm}
\usepackage{hyperref}
\usepackage{mathrsfs}
\usepackage{xcolor,color,graphicx,graphics}
\usepackage[all]{xy}
\usepackage{latexsym,amssymb,amsmath,amsfonts} 
\usepackage[english]{babel} 
\usepackage[OT1]{fontenc}
\usepackage[latin1]{inputenc}
\usepackage{makeidx}
\usepackage[normalem]{ulem}
\usepackage{hyperref}
\usepackage{color,graphicx,graphics,wrapfig,epsf}
\usepackage{subfig}
\usepackage{mwe}
\usepackage{orcidlink} 
\hypersetup{urlcolor=BlueViolet,
	    citecolor=Plum,
	    linkcolor=PineGreen}
\usepackage[dvipsnames]{xcolor}

\usepackage[labelfont=bf]{caption}

\hypersetup{
    colorlinks=true,
    linkcolor=Blue,
    filecolor=Blue,
    urlcolor=MidnightBlue,
    citecolor=Blue,
   pdftitle={Cooling age}
}

\begin{document}



\title{Heat capacity and thermal expansion of Debye crystals in Snyder type
backgrounds}

\author{Anna Pacho\l}
\email[E-mail: ]{anna.pachol@usn.no}
\affiliation{ Department of Microsystems, University of South-Eastern Norway, Campus Vestfold, Norway}

\author{Aneta Wojnar}
\thanks{Corresponding author}
\email[E-mail: ]{aneta.wojnar@uwr.edu.pl}
\affiliation{Institute of Theoretical Physics, University of Wroc\l aw, pl. Maxa Borna 9, 50-206 Wroc\l aw, Poland}

\begin{abstract}
Extending our previous analysis of Einstein crystals in noncommutative Snyder background \cite{pachol2026einstein}, we investigate the thermodynamic consequences of noncommutative background influencing the Debye model of lattice vibrations. We show that while the conventional cubic temperature dependence of the low-temperature heat capacity is preserved at leading order, Snyder (or GUP)-type models generate a correction proportional to the fourth power of temperature. This provides a distinct thermodynamic signature of the oscillator spectrum in systems possessing a continuous distribution of acoustic phonon frequencies in the presence of noncommutativity. Moreover, within the quasi-harmonic Mie-Gr\"neisen-Debye framework, we derive corrections to the thermal expansion coefficient, thereby identifying a complementary thermodynamic observable for probing gravitational effects at the quantum level.
\end{abstract}

\maketitle

\section{introduction}

One of the major challenges of modern physics is the identification of experimentally accessible signatures of new physics beyond the established frameworks of quantum mechanics and general relativity. The interplay between quantum mechanics and gravity, as well as possible low-energy manifestations of quantum nature of gravity, have been investigated in a variety of contexts, including modifications of canonical commutation relations \cite{pachol2026einstein,Pikovski2012,Marin2013,Bawaj2015,Bosso2017optics,Campbell2023,Pachol:2023tqa,Pachol:2024hiz}, quantum effects arising from time dilation \cite{Zych2016}, quantum-gravity-induced nonlocality \cite{Belenchia2016}, and gravitationally induced quantum decoherence \cite{Donadi2025}. Despite substantial theoretical and experimental efforts, the identification of quantum gravitational effects in laboratory experiments remains an open challenge \cite{Bose2025,Bose:2026dag}.

Recent advances in quantum sensing, optomechanics, matter-wave interferometry, and precision measurements have enabled experimental investigations of quantum phenomena in increasingly massive systems \cite{Pedalino2026}, thereby opening new perspectives for laboratory tests of gravity at the quantum level and possible low-energy manifestations of quantum gravity \cite{Bose2025,Bose:2026dag}. In this context, noncommutative geometry and generalized uncertainty principle (GUP) models provide effective phenomenological frameworks for exploring potential departures from canonical quantum mechanics without requiring direct access to Planck-scale energies.

While existing investigations of deformed quantum dynamics have largely focused on mechanical oscillators and selected collective vibrational modes \cite{chang2002exact,chang2002effect,Marin2013,Bawaj2015,Bosso2017optics,Campbell2023}, the thermodynamic properties of crystalline solids offer a complementary avenue for probing such modifications. In these systems, microscopic departures from canonical quantum mechanics may affect the statistical properties of lattice vibrations and, consequently, macroscopic thermodynamic observables.

A particularly interesting framework in this regard is Snyder noncommutative spacetime, which introduces modifications to the canonical Heisenberg algebra while preserving Lorentz symmetry. The noncommutativity of spacetime coordinates and the associated modification of the phase-space commutation relations modify the quantum dynamics of harmonic oscillators. Crystalline solids, whose vibrational thermodynamic properties arise from a large number of quantized vibrational modes, therefore provide a natural setting for investigating the collective thermodynamic consequences of such deformations.

In this paper, we extend our previous analysis of solids modelled as Einstein crystals, i.e., sets of independent harmonic oscillators of identical frequency, in noncommutative backgrounds \cite{pachol2026einstein} to the Debye model of lattice vibrations. This model provides a more realistic description of the vibrational properties of crystalline solids by accounting for a continuous spectrum of acoustic phonon frequencies. Within the quasi-harmonic approximation, corrections to the internal energy and heat capacity can be related to modifications of thermal expansion through the coupling between lattice vibrations and the elastic properties of the solid, as described by the Mie-Gr\"uneisen-Debye framework \cite{poirier2000introduction}. Unlike the isochoric heat capacity, thermal expansion explicitly probes the volume dependence of the vibrational free energy and is therefore sensitive to the interplay between microscopic quantum dynamics and macroscopic elastic and thermal responses. This makes the Mie-Gr\"uneisen-Debye framework particularly interesting for identifying potentially measurable signatures of Snyder noncommutativity or GUP-type models.

An essential distinction between the Einstein and Debye models in noncommutative (or GUP) background arises from the frequency dependence of the corrections to the oscillator energy spectrum. In the Einstein model, all oscillators have the same characteristic frequency, and both the conventional heat capacity and its first-order Snyder correction are exponentially suppressed at low temperatures \cite{pachol2026einstein}. In contrast, the continuous acoustic phonon spectrum of the Debye model, considered in this paper, allows different frequency regions to contribute differently to the  thermodynamic corrections arising from noncommutativity. The presence of gapless acoustic modes gives rise to a qualitatively different low-temperature behaviour.

We show that, while the conventional cubic temperature dependence of the low-temperature heat capacity is preserved at leading order, the Snyder noncommutativity generates a correction proportional to the fourth power of temperature. This additional power-law contribution constitutes a characteristic thermodynamic prediction of the Debye model considered in the noncommutative background, absent in its Einstein counterpart. We further investigate how the deformation affects thermal expansion within the Mie-Gr\"uneisen-Debye framework, thereby establishing a connection between quantum gravity inspired modifications of microscopic dynamics and experimentally accessible thermophysical properties of crystalline solids.

\section{Oscillator in Snyder (GUP) background}
Starting with the Hamiltonian of a 1D harmonic oscillator\footnote{We note that we use the 1D Snyder algebra and apply 1D spectrum to each normal mode, as a phenomenological model. 3D Snyder atomic system needs not automatically reduce to independent, identically deformed 1D normal modes. But following \cite{chang2002exact}, the first-order thermodynamic energy of the isotropic 3D oscillator agrees with that of three independent 1D deformed oscillators of the same frequency, even though their individual energy levels are different.} $$\hat{H}=\frac{1}{2}\mu \omega ^{2}\hat{x}^{2}+\frac{1}{2\mu }\hat{p}^{2}$$ we want to incorporate the modifications arising from noncommutative background (or GUP corresponding to the modified Heisenberg commutation relation). For this purpose we use the Snyder model, where new terms in $\hat x$ representation lead to corrections in the Hamiltonian, see Appendix \ref{app:Snyder} for a short revision.  It has been shown \cite{chang2002exact} that the Schrodinger equation in the presence of the
modified quantum mechanical phase space relations can be solved analytically and we use this solution (adapted to the Snyder model) here.
For Snyder case the energy levels can be written as
\begin{eqnarray}
E_{\tilde n} &=&\hbar\omega \left[ \left( \tilde n + \frac{1}{2}\right)\sqrt{1 + A^2 } + \left(\tilde n^2+\tilde n+\frac{1}{2}\right)A\right]\nonumber\\
\tilde n&=&0,1,2\ldots,
\label{En1D_27short}
\end{eqnarray} 
where $A(\omega)=\frac{1}{2}\mu\hbar\omega\theta$ is linear in noncommutativity parameter $\theta$ (see Appendix \ref{app:Snyder}), $\mu$ is the mass of the oscillator and $\omega$ its frequency.
Since the term $A^2$ is considered to be small
we use the approximation $\sqrt{1+A^2}\approx 1+A^2/2$ and neglect the $A^2$ order terms \cite{pachol2026einstein}. Then the energy becomes
\begin{eqnarray}\label{En_app}
E_{\tilde n} &=&
\frac{\hbar\omega}{2}(1+A)  +\hbar\omega\left[\tilde n(1+A) + \tilde n^2A\right].
\end{eqnarray} 
For the undeformed limit $A\to 0$ the energy eigenvalues of the oscillator 
take the usual quantized, but undeformed, form, $E_{\tilde n}^\text{undef}=\hbar\omega \left(n + \frac{1}{2}\right)$. 
However, in the presence of the corrections (which could be interpreted as new physical effects that arise in quantum theory), we can see that the energy level with $\tilde n=0$, which is the ground state, has the deformed energy
$ E^\text{def}_{0} = 
\frac{\hbar\omega}{2} (1+A)$.

Let us recall the partition function of a 1D oscillator in the noncommutative case with the energy eigenvalues \eqref{En_app} \cite{pachol2026einstein}. 
Working with the standard notation, that is, $\beta=\frac{1}{k_BT}$, the partition function of the considered case is\footnote{It was shown in \cite{pachol2026einstein} that the above series is convergent for $A >-\frac{1}{2}$.
}
\begin{align}
    Z&=\sum_{\tilde n=0}^\infty e^{-\frac{E_{\tilde n}}{k_BT}}
\label{sum}
    =e^{-\beta E_0}\sum_{\tilde n=0}^\infty e^{-\beta\hbar\omega \left[\tilde  n(1+A) + \tilde n^2A\right]}\nonumber\\
    &\approx e^{-\frac{\beta\hbar\omega}{2}}\Big(\frac{e^{\beta\hbar\omega}}{e^{\beta\hbar\omega}-1}-A\beta\hbar\omega \frac{e^{\beta\hbar\omega}(e^{\beta\hbar\omega}+1)^2}{2(e^{\beta\hbar\omega}-1)^3}
     \Big),
\end{align}
where the first order correction to the undeformed partition function $Z_{\rm undef}$ is clear.

The average quantum number of such oscillator is given by
\begin{align}\label{srednia}
     \langle\tilde n \rangle =&\frac{1}{Z} \sum_{\tilde n} \tilde n e^{-\beta \left[\frac{\hbar\omega}{2}(1+A)  +\hbar\omega[{\tilde n}(1+A) + {\tilde n}^2A]\right]}\\
     \approx&\frac{1}{Z}e^{-\beta\frac{\hbar\omega}{2}(1+A) }  \sum_{\tilde n=0}^\infty \tilde n e^{-\beta\hbar\omega \tilde n}\Big( 
     1-A\beta\hbar\omega[\tilde n+\tilde n^2]
     \Big)\nonumber
\end{align}
Each of these terms can now be summed over (by using the techniques introduced in \cite{pachol2026einstein} for $Z$), giving
\footnotesize{
\begin{equation}
   n\approx
     \frac{e^{\beta\hbar\omega-\beta E^\text{def}_0}}{Z(e^{\beta\hbar\omega}-1)^2}\left[1-A\beta\hbar\omega\left(\frac{e^{\beta\hbar\omega}+1}{e^{\beta\hbar\omega}-1}+ 
\frac{(4e^{\beta\hbar\omega}+e^{2\beta\hbar\omega} +1) }{(e^{\beta\hbar\omega}-1)^2}
     \right)\right].
\end{equation}}\normalsize
Using the expression for $E^\text{def}_0$ in the above formula and expanding in $A$ up to the first order, one gets
\begin{equation}\label{quantum_number}
   n\approx\frac{1}{e^{\beta\hbar\omega}-1}
-2 A\frac{ \beta\hbar\omega e^{\beta\hbar\omega} \left(e^{\beta\hbar\omega}+1\right)}{\left(e^{\beta\hbar\omega}-1\right)^3}.
\end{equation}
The requirement that the quantum number is postive gives bounds on $A$ and noncommutative parameter $\theta$ which are discussed in Appendix \ref{app:bounds}.

We now extend this analysis to the vibrational degrees of freedom of
a crystalline solid. To this end, we first recall the conventional description of lattice vibrations within the harmonic
approximation and introduce the corresponding Debye density of states.

\section{Vibrations in solids}

\subsection{Undeformed case: Debye model}
For a theoretical description of crystallized materials one can consider the statistical mechanics of harmonic oscillators. For instance, a diatomic molecule
behaves as an oscillator, the chemical bond between the atoms periodically changing its length with time in the classical description. 

For molecules consisting of more than $2$ atoms, vibrations become more complicated and
involve all $N$ atoms. Within the harmonic approximation, the interatomic potential
energy is expanded up to the second order in the atomic displacements from their equilibrium positions. The resulting
equations of motion are linear and can therefore be diagonalized in terms of normal modes. Each normal mode
describes a collective vibration of the lattice and behaves dynamically as an independent harmonic oscillator.

Normal modes can be considered quantum mechanically as independent quantum oscillators. Then the
vibrational partition function of the molecule is a product of partition functions of individual normal modes and the
internal energy is a sum of internal energies of these modes. The latter is the consequence of the independence of the
normal modes.

For a 3D crystal containing N atoms, there are 3N vibrational degrees of freedom. In the thermodynamic limit, the three modes corresponding to uniform translations do not affect the bulk thermodynamic properties.
For a monatomic crystal, the vibrational spectrum consists of three acoustic branches, conventionally identified as
one longitudinal and two transverse polarizations.

Within the isotropic Debye approximation, we replace
the three acoustic branches by three effective branches characterized
by the same mean sound velocity $v_m$.
For sufficiently small wave vectors, the dispersion
relation is linear. Following the Debye approximation,
we extend this linear relation,
\begin{equation}\label{disp}
\omega_\mathbf{k} = v_m |\mathbf{k}|,
\end{equation}
to the entire vibrational spectrum. Using the linear dispersion relation \eqref{disp}, the number 
of allowed wave vectors $dn$ within a spherical shell of radius 
$k$ and thickness $dk$ can be expressed in terms of the number 
of normal modes in the angular frequency interval 
$(\omega,\omega+d\omega)$ as
\begin{equation}
    dn_\omega=\sigma(\omega)d\omega,
\end{equation}
where $\sigma(\omega)$ is the density of vibrational states 
per unit angular frequency, given by
\begin{equation}\label{rho_om}
    \sigma(\omega)=\frac{3V}{2\pi^2 v_m^3}\omega^2.
\end{equation}

This is the conventional density of vibrational states in the Debye approximation. It already includes
the contributions of all three acoustic polarizations.
The Debye model assumes that the linear dispersion relation and the corresponding density of states remain valid
throughout the vibrational spectrum, up to a maximum frequency $\omega_D$, known as the Debye frequency. This cutoff is
determined by requiring that the total number of vibrational modes equals $3N$
$$3N=\int_0^{\omega_D} d\omega \sigma(\omega)=\frac{3V}{2\pi^2 v_m^3}\int_0^{\omega_D} \omega^2 d\omega=\frac{V}{2\pi^2 v_m^3}\omega_D^3$$
leading to 
$$\omega_D^3=\frac{6N\pi^2v_m^3}{V}$$
since $V=Nl^3$, with $l$ being the crystal lattice spacing, we get
$$\omega_D=\left(6\pi^2\right)^\frac{1}{3}\frac{v_m}{l},$$
therefore from \eqref{rho_om},
\begin{equation}\label{rho_D}
    \sigma(\omega)=\frac{9Nl^3}{6\pi^2v_m^3}\omega^2
    =9N\frac{\omega^2}{\omega_D^3},\qquad 0\leq\omega\leq\omega_D.
\end{equation}
The corresponding Debye temperature is defined by
\begin{equation}\label{Temp_D}
    T_D=\frac{\hbar\omega_D}{k_B}=\frac{\hbar v_m}{k_B}(6\pi^2\frac{N}{V})^\frac{1}{3}.
\end{equation}
These results provide the conventional description of the vibrational spectrum of the crystal.\\

An important assumption of our approach is that the Snyder model modifies the quantum energy
spectrum associated with each normal mode, while leaving the underlying classical dispersion relation and the density
of vibrational states unchanged. In particular, we assume that the allowed wave vectors, the sound velocity $v_m$, and
the Debye cutoff $\omega_D$ are determined by the conventional lattice dynamics such that the density of states entering the thermodynamic calculations remains unchanged, i.e. \eqref{rho_om} holds. The noncommutative corrections are introduced exclusively through the energy levels and statistical properties of the individual
normal modes.
This is what we use as the Snyder-Debye model considered below.
\subsection{Snyder-Debye model} 
We now apply the modified oscillator spectrum \eqref{En_app} to the normal modes of the crystalline solid.
Considering each $\mathbf{k}$-mode as an independent
harmonic oscillator:
\begin{equation}\label{En_approx}
E_{\mathbf{k},\tilde n_{\mathbf{k}}} =
\frac{\hbar\omega_{\mathbf{k}}}{2}(1+A(\omega))  +\hbar\omega_{\mathbf{k}}\left[\tilde n_\mathbf{k}(1+A(\omega)) + \tilde n_\mathbf{k}^2A(\omega)\right],
\end{equation}
where $\mathbf{k}=(k_\alpha$) are wave vector components with $\alpha=x,y,z$ denoting direction. One quantum of the energy in the $\mathbf{k}$-mode is called phonon and the quantum number $\tilde n_\mathbf{k}$ is the number of phonons in the $\mathbf{k}$-mode\footnote{Each normal mode, labeled by \(\mathbf k\), is treated as an independent 1D Snyder oscillator. We assume that the deformation does not couple different normal modes, so that their statistical independence is preserved.}.

All modes contribute to the internal energy
\begin{eqnarray}\label{U1}
U&=&3\sum_{\mathbf{k}} \langle E_{\mathbf{k},\tilde n_{\mathbf{k}}} \rangle\\&=&3\sum_{\mathbf{k}}\left(
\frac{\hbar\omega_{\mathbf{k}}}{2}(1+A)  +\hbar\omega_{\mathbf{k}}\left[\langle \tilde n_\mathbf{k}\rangle(1+A) + \langle \tilde n_\mathbf{k}^2\rangle A\right]\right).\nonumber
\end{eqnarray}
Using \eqref{quantum_number} the square of the average quantum number of an oscillator, $\langle n^2\rangle$,
is given by\footnote{For an undeformed harmonic oscillator (or single bosonic mode) in thermal equilibrium with mean occupation \(\langle \tilde n \rangle = n\), the second moment of occupation number under Bose-Einstein statistics is:
\(\langle \tilde n^{2}\rangle =\tilde{n}(2\tilde{n}+1)=2\tilde{n}^{2}+\tilde{n}\)
where \(\tilde n = \frac{1}{e^{\beta\hbar\omega} - 1}\) leading to: $\langle \tilde n^{2}\rangle=\frac{e^{\beta\hbar\omega} + 1}{(e^{\beta\hbar\omega} - 1)^2}$.}
\begin{align}\label{srednia2}
     \langle\tilde n^2\rangle =&\frac{1}{Z} \sum_{\tilde n} \tilde n^2 e^{-\beta \left[\frac{\hbar\omega}{2}(1+A)  +\hbar\omega[{\tilde n}(1+A) + {\tilde n}^2A]\right]}\nonumber\\
     \approx & \frac{e^x+1}{\left(e^x-1\right)^2}-\frac{A x \left(24 e^{2 x}+4 e^{3 x}+12 e^x\right)}{2 \left(e^x-1\right)^4}
\end{align}
where we have introduced $x=\beta\hbar\omega_\textbf{k}$. Note that:
$${A\langle\tilde n^2\rangle}\sim A\frac{e^x+1}{\left(e^x-1\right)^2}+O(A^2).$$
Therefore,
\footnotesize{
\begin{align}\label{Esrednia2} 
&\langle E_{\mathbf{k},\tilde n_{\mathbf{k}}} \rangle\\
&=\hbar\omega_{\mathbf{k}}
\left(
\frac{1}{e^{x}-1}+
\frac{1}{2}  +A(\omega)\left[
\frac{1}{2}
+ \frac{e^{2x}(1 -2 x)-2 x e^{x} -1}{\left(e^{x}-1\right)^3}
 \right]\right)\nonumber 
\end{align}}\normalsize
and
\begin{eqnarray}\label{Uzn}
U&=& \int_0^{\omega_D}d\omega \rho(\omega)\langle E(\omega)\rangle=\nonumber \\
&=& U^\text{NC}_{0} + \frac{9N}{\omega_D^3} \hbar\int_0^{\omega_D}d\omega 
\left(\frac{\omega^3}{e^{\beta\hbar\omega}-1}\right)\\
 &\times&  \left[1 + A_D\frac{\omega}{\omega_D}\frac{e^{2\beta\hbar\omega}(1 -2 \beta\hbar\omega)-2 \beta\hbar\omega e^{\beta\hbar\omega} -1}{\left(e^{\beta\hbar\omega}-1\right)^2} \right]\nonumber
\end{eqnarray}
where we have used  $A(\omega)=A_D\frac{\omega}{\omega_D} $ with $A_D=\frac12\mu\hbar\omega_D\theta$ and we have integrated the terms with $\frac{1}{2}$ in \eqref{Esrednia2} to obtain:
\begin{equation}\label{U0}
    U^\text{NC}_{0}= 9N k_BT_D\left(
\frac{1}{8} + \frac{A_D}{10}\right)=U_0+U_0^{\text{def}},
\end{equation}
with the zero-point energy contributions given by
\begin{equation}
    U_0 = \frac{9}{8}Nk_BT_D,
    \qquad
    U_0^{\rm def} = \frac{9}{10}Nk_BT_DA_D.
\end{equation}
For $k_BT << \hbar\omega_D$ , the remaining integral \eqref{Uzn} converges at
$\omega<< \omega_D$ and one can extend the upper limit of integration to infinity, such that the internal energy in the low-temperature regime $k_BT << \hbar\omega_D$.
The internal energy \eqref{Uzn} can be
written as
\begin{equation}\label{Uzn2}
    U = U_{\rm undef} + U_{\rm def},
\end{equation}
where (for $A\to 0$)
\begin{equation}
    U_{\rm undef} = U_0 + \frac{3\pi^4}{5} Nk_B T
    \left(\frac{T}{T_D}\right)^3,
\end{equation}
and
\begin{equation}
    U_{\rm def} = U_0^{\rm def}
    -216NA_D k_B T
    \left(\frac{T}{T_D}\right)^4
    \left[\frac{4\pi^4}{45}+\zeta(5)\right].
\end{equation}
The specific heat at constant volume $C_V$ is obtained by
differentiating \eqref{Uzn2} with respect to temperature and reads (for $T\ll T_D$)
\begin{align}\label{cv}
    C_V =& \left(\frac{\partial U}{\partial T}\right)_V \\
    =& \frac{12\pi^4}{5}Nk_B
    \left(\frac{T}{T_D}\right)^3
    \left[
    1-A_D\frac{T}{T_D}
    \left(40+\frac{450\zeta(5)}{\pi^4}\right)
    \right].\nonumber
\end{align}
Thus, the deformation introduces a $T^4$ correction
to the standard Debye $T^3$ law. Since the specific heat cannot be negative for the considered physical systems, we have a critical value of the noncommutativity parameter $\theta$
\begin{equation}
    \theta_{\mathrm{crit}}^{(C_V)}(T)=
    \frac{2}{\mu k_B T
    \left(40+\frac{450\zeta(5)}{\pi^4}\right)}.
\end{equation}
As in our previous work \cite{pachol2026einstein}, it is sensitive to the temperature range. For instance, for aluminium at room temperature ($T=300\,\mathrm{K}<T_D$)\footnote{by taking the numerical values, we relate here to the experiment proposed in \cite{Wojnar:2026jqd}.},
the critical value of the deformation parameter is
\begin{equation}
    \theta_{\mathrm{crit}}^{(C_V)}
    \simeq 2.405\times10^{44}\,\mathrm{kg^{-1}J^{-1}}.
\end{equation}

\begin{figure}[ht]
     \includegraphics[scale=0.40]{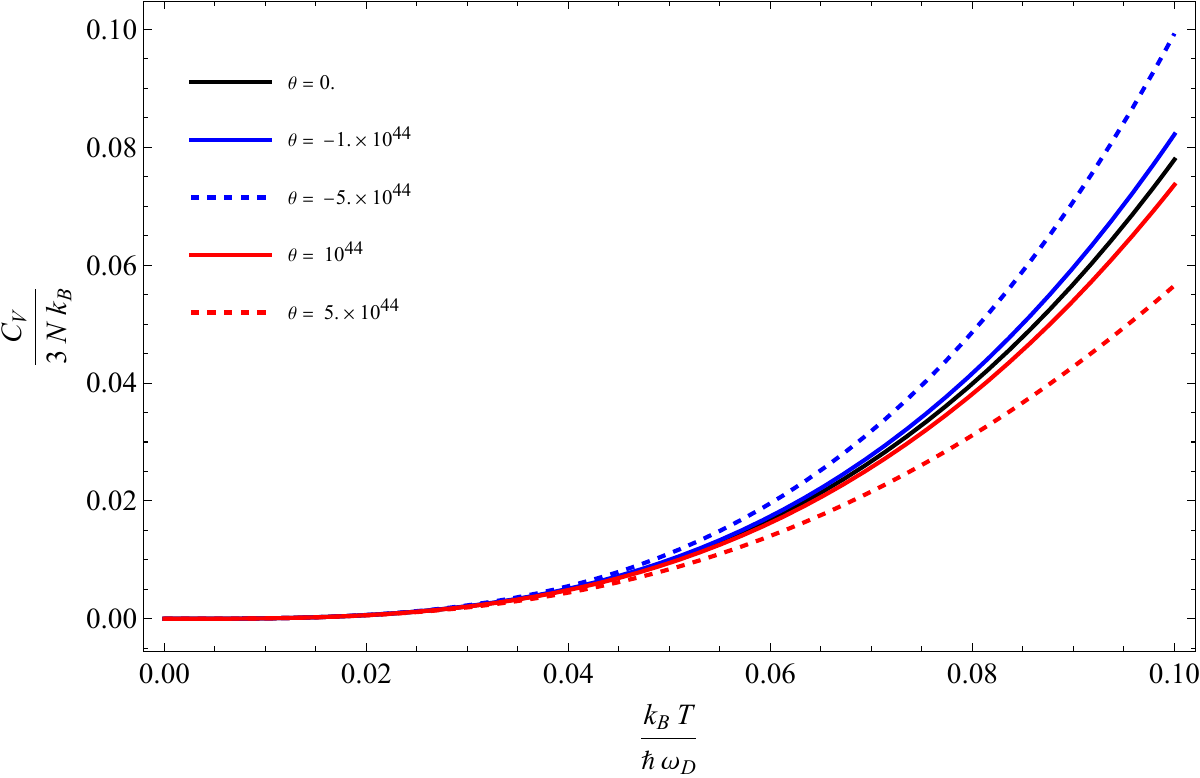}
     \caption{\small{Normalized heat capacity $C_V/(3Nk_B)$ of aluminium
as a function of the dimensionless temperature
$k_BT/(\hbar\omega_D)=T/T_D$ for different values of the
deformation parameter $\theta$. The Debye temperature is
set to $T_D=396\,\mathrm{K}$ obtained in \cite{Wojnar:2026jqd} from seismic and muon data provided in \cite{matsushima2024joint}.
The atomic mass of aluminium is taken to be
$\mu=4.48\times10^{-26}\,\mathrm{kg}$.
The undeformed case ($\theta=0$) corresponds to the standard
Debye model. All curves are obtained within the
low-temperature approximation.}}
\end{figure}

\section{Lower temperatures}
The Debye model provides a particularly good description of the low-temperature thermodynamic properties of crystalline solids, where the dominant contribution to the vibrational energy arises from long-wavelength acoustic phonons\footnote{where phonon spectrum has frequencies higher than the Debye cut-off frequency.}. The approximation is especially suitable for monatomic solids with relatively simple crystal structures, such as face-centred cubic (FCC) and body-centred cubic (BCC) metals, for which the vibrational spectrum consists exclusively of acoustic branches. For crystals with more than one atom per primitive unit cell, such as simple ionic crystals (e.g., NaCl and KCl), the Debye approximation also remains applicable at sufficiently low temperatures, where the contributions from optical phonon modes are suppressed.

The Debye model approximates the phonon density of states by a quadratic frequency dependence, terminating at the Debye cutoff frequency $\omega_D$, which is determined by the conservation of the total number of vibrational modes. Although this approximation does not reproduce the detailed structure of the actual phonon spectrum, it captures its essential low-frequency behaviour. Consequently low-temperature thermodynamic predictions are relatively insensitive to the precise form of the phonon density of states at higher frequencies. This regime is therefore particularly suitable for investigating the corrections to the thermodynamic properties of crystalline solids arising from the underlying noncommutative or GUP backgrounds.

\subsection{Thermal expansion coefficient}
Within the strictly harmonic Debye model, phonon frequencies are independent of volume, and thermal expansion is absent. To account for thermal expansion, we extend the Debye model within the quasi-harmonic approximation, employing the Mie-Gr\"uneisen-Debye (MGD) framework, in which phonon frequencies are allowed to depend on volume. This approach provides a successful description of the thermal expansion of many simple crystalline solids, including monatomic metals and solid noble gases, within its range of validity.

The thermal expansion coefficient can be defined as \cite{huang2009introduction}\footnote{The thermal pressure is directly proportional to the internal vibrational energy \(U_{\text{vib}}\):
\(P_{\text{th}}=\frac{\gamma }{V}U_{\text{vib}}\)
where \(\gamma = -\frac{d \ln T_D}{d \ln V}\) is the Gr\"uneisen parameter discussed later.
Differentiating both sides with respect to \(T\) at constant volume immediately gives:
\(\left(\frac{\partial P}{\partial T}\right)_{V}=\frac{\gamma }{V}\left(\frac{\partial U_{\text{vib}}}{\partial T}\right)_{V}=\frac{\gamma C_{V}}{V}\)
Substituting this into the definition yields Gr\"uneisen's law:
\(\alpha _{V}=\frac{\gamma C_{V}}{K_TV}\).}
\begin{equation}\label{av}
    \alpha_V 
    = \frac{1}{K_T}
    \left(\frac{\partial P_\text{th}}{\partial T}\right)_V,
\end{equation}
where \(K_T\) is the isothermal bulk modulus and $P_\text{th}$ the thermal pressure.

To show the relation with the internal energy obtained in the previous section,
let us re-write the Debye internal energy \eqref{Uzn2} as
\begin{equation}
    U(T,V) =U_0 + U_\text{th},
\end{equation}
where now we define the temperature dependent part as $U_\text{th}= a(V)T^4 + b(V)T^5$
with 
\begin{equation}
   a(V) = \frac{3\pi^4 Nk_B}{5T_D^3(V)},
\end{equation}
and
\begin{equation}
  b(V) = -\frac{216NA_D(V)k_B}{T_D^4(V)}
    \left[\frac{4\pi^4}{45}+\zeta(5)\right].
\end{equation}
Since $U(T,V)$ can be related to the thermal expansion coefficient $\alpha _{V}$ by using
the thermodynamic equation of state 
\begin{equation}
\left(\frac{\partial U_{\text{th}}}{\partial V}\right)_T = T\left(\frac{\partial P_{\text{th}}}{\partial T}\right)_V - P_{\text{th}}.
\end{equation}
This gives (taking \(P = P_0 + P_{\text{th}}\))
\begin{equation}
T\left(\frac{\partial P_\text{th}}{\partial T}\right)_{V}-P_\text{th}=\frac{d{a}}{dV}T^{4}+\frac{d{b}}{dV}T^{5},
\end{equation}
the left-hand side can be rewritten using the quotient rule as
\begin{equation}
T^{2}\frac{\partial }{\partial T}\left(\frac{P_{\text{th}}}{T}\right)_{V}=\frac{d{a}}{dV}T^{4}+\frac{d{b}}{dV}T^{5}.
\end{equation}
Dividing both sides by \(T^{2}\) and integrating it with respect to \(T\) (note that \(P_{\text{th}} \to 0\) faster than \(T\) as \(T \to 0\)), the thermal pressure reads:
\begin{equation}
P_{\text{th}}=\frac{1}{3}\frac{d{a}}{dV}T^{4}+\frac{1}{4}\frac{d{b}}{dV}T^{5}.
\end{equation}
Now let us differentiate \(P_{\text{th}}\) with respect to \(T\) at constant \(V\):
$$\left(\frac{\partial P_{\text{th}}}{\partial T}\right)_{V}=\frac{4}{3}\frac{d{a}}{dV}T^{3}+\frac{5}{4}\frac{d{b}}{dV}T^{4}$$
and divide it by \(K_T\) we get \eqref{av}:
$$\alpha _{V}=\frac{1}{K}\left[\frac{4T^{3}}{3}\frac{d{a}}{dV}+\frac{5T^{4}}{4}\frac{d{b}}{dV}\right].$$
Consequently, the thermal expansion coefficient
is given by\footnote{Since \(A(\omega) = A_D \frac{\omega}{\omega_D}\) implies \(A_D(V) \sim \omega_D(V) \sim T_D(V)\) }
\begin{align}
    \alpha_V &= -\frac{12\pi^4 Nk_B}{5K T_D}
    \frac{dT_D}{dV}
    \left(\frac{T}{T_D}\right)^3\nonumber\\
   & \times
    \left[
    1-A_D\frac{T}{T_D}
    \left(30+\frac{675\zeta(5)}{2\pi^4}\right)
    \right].
\end{align}

\subsubsection{Simplified case}
Assuming that the mean sound velocity $v_m$ is independent
of volume, $ \frac{dT_D}{dV}=-\frac{T_D}{3V}$ and then we obtain
\begin{equation}
    \alpha_V =
    \frac{4\pi^4 Nk_B}{5K_T V}
    \left(\frac{T}{T_D}\right)^3
    \left[
    1-\frac{\mu k_B T\theta}{2}
    \left(30+\frac{675\zeta(5)}{2\pi^4}\right)
    \right].
\end{equation}
Using the relation $N/V=\rho/\mu$, where $\rho$ is the
mass density and $\mu$ is the atomic mass, the
thermal expansion coefficient can be expressed as
\begin{equation}\label{alpha1}
    \alpha_V =
    \frac{4\pi^4 \rho k_B}{5K_T\mu}
    \left(\frac{T}{T_D}\right)^3
    \left[
    1-\frac{\mu k_BT\theta}{2}
    \left(30+\frac{675\zeta(5)}{2\pi^4}\right)
    \right].
\end{equation}

\begin{figure}[ht]
     \includegraphics[scale=0.40]{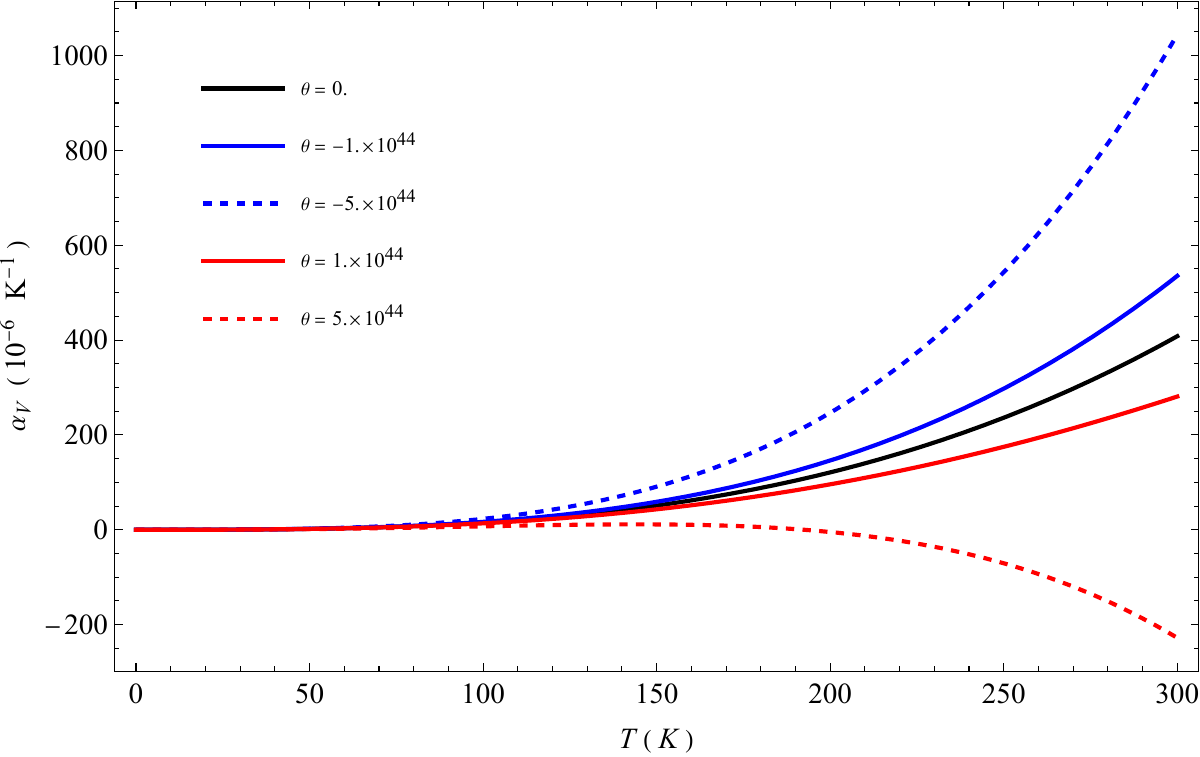}
     \caption{Thermal expansion coefficient $\alpha_V$ 
of aluminium, from \eqref{alpha1}, as a function of temperature $T$ for different
values of the noncommutativity parameter $\theta$.
The material parameters are set to
$T_D=396\,\mathrm{K}$,
$K_S\approx K_T=65.99\,\mathrm{GPa}$,
$\rho=2.58\,\mathrm{g\,cm^{-3}}$ measured in \cite{matsushima2024joint}, and
$\mu=4.48\times10^{-26}\,\mathrm{kg}$.
The black solid curve ($\theta=0$) represents the standard
Debye model. Positive (negative) values of $\theta$ suppress
(enhance) the thermal expansion coefficient.
}\label{fig2}
\end{figure}
Let us notice that for the undeformed case, there exists a well-known discrepancy between theoretical prediction and experiment. 
This discrepancy arises primarily from the additional simplifying assumptions adopted here within the Mie-Gr\"uneisen-Debye framework, particularly the neglect of the volume dependence of the mean sound velocity which can significantly underestimate the thermal expansion coefficient.
 Moreover, the low-temperature approximation becomes unreliable as the temperature approaches the Debye temperature. Additional contributions, such as electronic excitations and intrinsic anharmonic effects, are also neglected. 

As suggested by the figure \ref{fig2}, there exists a critical value of a sufficiently large noncommutativity parameter for which the thermal expansion changes its nature in comparison to the undeformed case.
\begin{equation}
\theta_{\mathrm{crit}}^{(\alpha_V)}(T)=
\frac{2}{\mu k_BT
\left(30+\frac{675\zeta(5)}{2\pi^4}\right)}.
\end{equation}
In order to fully analyze its possible applicability for searching noncommutativity effects in material properties, apart from the high precision experiments, one needs to take into account the mentioned effects which we do not considered here.

\subsubsection{$v_m=v_m(V)$}
Taking into account the volume dependence of the mean
sound velocity $v_m=v_m(V)$, the derivative of the Debye temperature
with respect to volume reads
\begin{equation}
    \frac{dT_D}{dV} =
    -\frac{T_D}{V}
    \left[
    \frac{1}{3}-\frac{V}{v_m}\frac{dv_m}{dV}
    \right].
\end{equation}
As before, using $N/V=\rho/\mu$, the thermal expansion coefficient becomes
\begin{align}
    \alpha_V &=
    \frac{12\pi^4\rho k_B}{5K_T\mu}
    \left(\frac{T}{T_D}\right)^3
    \left[
    \frac{1}{3}-\frac{V}{v_m}\frac{dv_m}{dV}
    \right]\nonumber\\
    &\times
    \left[
    1-\frac{\mu k_BT\theta}{2}
    \left(30+\frac{675\zeta(5)}{2\pi^4}\right)
    \right].
\end{align}
For practical applications, it is convenient to express
the volume derivative of the mean sound velocity in
terms of its pressure derivative,
\begin{equation}
    \left(\frac{\partial v_m}{\partial V}\right)_T =
    -\frac{K_T}{V}
    \left(\frac{\partial v_m}{\partial P}\right)_T,
\end{equation}
where \(P\) denotes the total hydrostatic pressure rather than its thermal contribution \(P_{\mathrm{th}}\) used previously, and the pressure derivative is evaluated at constant temperature.
The thermal expansion coefficient can therefore be
expressed entirely in terms of experimentally accessible
material properties and the deformation parameter:
\begin{align}\label{alpha2}
    \alpha_V &=
    \frac{12\pi^4\rho k_B}{5K_T\mu}
    \left(\frac{T}{T_D}\right)^3
    \left[
    \frac{1}{3}+\frac{K_T}{v_m}
    \left(\frac{\partial v_m}{\partial P}\right)_T
    \right]\nonumber\\
    &\times
    \left[
    1-\frac{\mu k_BT\theta}{2}
    \left(30+\frac{675\zeta(5)}{2\pi^4}\right)
    \right].
\end{align}

\subsection{Gr\"uneisen parameters}

The Gr\"uneisen parameter provides a measure of the coupling
between lattice vibrations and changes in the volume of a solid.
It characterizes how the vibrational frequencies respond to
compression or expansion and therefore plays an important role
in describing the thermal and elastic properties of crystalline
materials.

In what follows, we distinguish between the thermodynamic
Gr\"uneisen parameter, $\gamma_{\rm th}$, and the Debye
Gr\"uneisen parameter, $\gamma_D$.

\subsubsection{Thermodynamic Gr\"uneisen parameter}

The thermodynamic Gr\"uneisen parameter is defined as\footnote{Compare with the formula for thermal coefficient discussed in footnote 7.}
\begin{equation}\label{gamma_th}
    \gamma_{\rm th} =
    \frac{\alpha_V K_T V}{C_V},
\end{equation}
where $K_T$ is the isothermal bulk modulus.

Since both the volume and the heat capacity are extensive
quantities, we can write
\begin{equation}
    V = N V_{\rm at} = \frac{NM}{\rho N_A},
    \qquad
    C_V = N c_V^{\rm at},
\end{equation}
where $M$ is the molar mass, $\rho$ is the mass density,
$N_A$ is the Avogadro constant, and $c_V^{\rm at}$ is
the heat capacity per atom at constant volume.
Consequently,
\begin{equation}\label{gamma_th_at}
    \gamma_{\rm th} =
    \frac{\alpha_V K_T M}
    {\rho N_A c_V^{\rm at}}.
\end{equation}

Let us now consider an isotropic elastic material.
Recall that the Debye temperature is given by
Eq.~\eqref{Temp_D}, where the mean sound velocity
can be determined from the measured longitudinal
and transverse sound velocities as ({see e.g. \cite{poirier2000introduction}})
\begin{equation}\label{mean_sound_velocity}
    v_m =
    \left[
    \frac{1}{3}
    \left(\frac{2}{v_S^3}+\frac{1}{v_P^3}\right)
    \right]^{-1/3}.
\end{equation}
The adiabatic bulk modulus $K_S$ and the shear modulus
$G$ are related to the mass density and the longitudinal
and transverse sound velocities, $v_P$ and $v_S$,
respectively, through
\begin{align}
    v_P = \sqrt{\frac{K_S+4G/3}{\rho}},\quad  v_S = \sqrt{\frac{G}{\rho}}.
\end{align}
These relations yield
\begin{equation}\label{bulk_acoustic}
    K_S = \rho\left(v_P^2-\frac{4}{3}v_S^2\right).
\end{equation}

Note that acoustic measurements provide the adiabatic
rather than the isothermal bulk modulus. The two moduli
are related through the thermodynamic identity
\begin{equation}
    \frac{K_S}{K_T} = \frac{C_P}{C_V}.
\end{equation}
Therefore, the thermodynamic Gr\"uneisen parameter can
equivalently be expressed as
\begin{equation}
    \gamma_{\rm th} =
    \frac{\alpha_V K_S V}{C_P}.
\end{equation}

Using Eq.~\eqref{bulk_acoustic}, we obtain
\begin{equation}\label{gamma_th_acoustic}
    \gamma_{\rm th} =
    \frac{\alpha_V M}{N_A c_P^{\rm at}}
    \left(v_P^2-\frac{4}{3}v_S^2\right),
\end{equation}
where $c_P^{\rm at}$ is the heat capacity per atom
at constant pressure.

In the low-temperature regime, where $C_P \simeq C_V$
and consequently $K_S \simeq K_T$, the above expression
reduces to
\begin{equation}\label{gamma_th_lowT}
    \gamma_{\rm th} \simeq
    \frac{\alpha_V M}{N_A c_V^{\rm at}}
    \left(v_P^2-\frac{4}{3}v_S^2\right).
\end{equation}

Although the mass density cancels out explicitly in
Eq.~\eqref{gamma_th_acoustic}, the theoretical prediction
for the thermal expansion coefficient derived in our
model still depends on $\rho$. An independent determination of the mass density is therefore required when testing the thermal expansion predicted within our Mie-Gr\"uneisen-Debye framework in Snyder noncommutative background.

\subsubsection{Debye Gr\"uneisen parameter}

The Debye Gr\"uneisen parameter is defined as
\begin{equation}\label{def_gru}
    \gamma_D =
    -\frac{\partial\ln T_D}{\partial\ln V}
    = -\frac{V}{T_D}
    \frac{\partial T_D}{\partial V}.
\end{equation}

This relation follows from the Maxwell relation and
the fact that, within the standard Debye model, the
entropy depends on volume only through the Debye
temperature $T_D(V)$. It holds even when
the volume dependence of the mean sound velocity
is taken into account.

If the mean
sound velocity depends on volume $v_m=v_m(V)$ then we use the chain rule 
\begin{equation}
    \frac{\partial T_D}{\partial V}
    = T_D\left[
    \frac{1}{v_m}\frac{\partial v_m}{\partial V}
    -\frac{1}{3V}
    \right]
\end{equation}
and substituting this expression into Eq.~\eqref{def_gru},
we obtain
\begin{equation}\label{gamma_D_volume}
    \gamma_D =
    \frac{1}{3}
    -\frac{V}{v_m}\frac{\partial v_m}{\partial V}
    = \frac{1}{3}
    -\frac{\partial\ln v_m}{\partial\ln V}.
\end{equation}
Hence, neglecting the volume dependence of the mean
sound velocity reduces the Debye Gr\"uneisen parameter
to $\gamma_D=1/3$.

Similarly as before, for practical applications, it is convenient to express
the volume derivative of the mean sound velocity in
terms of its pressure derivative. Using the definition
of the isothermal bulk modulus,
\begin{equation}
    K_T = -V\left(\frac{\partial P}{\partial V}\right)_T,
\end{equation}
we obtain
\begin{equation}
    \left(\frac{\partial v_m}{\partial V}\right)_T
    = -\frac{K_T}{V}
    \left(\frac{\partial v_m}{\partial P}\right)_T.
\end{equation}
Consequently, the Debye-Gr\"uneisen parameter reads\footnote{Note that $K_T$ is modified by the noncommutativity, see an analogous result in \cite{Wojnar:2026jqd}. As we will see below, within our approximation, it will be determined by experimental data.}
\begin{equation}\label{gamma_D_pressure}
    \gamma_D =
    \frac{1}{3}
    +\frac{K_T}{v_m}
    \left(\frac{\partial v_m}{\partial P}\right)_T.
\end{equation}

Furthermore, differentiating Eq.~\eqref{mean_sound_velocity}
with respect to pressure at constant temperature yields
\begin{equation}
    \left(\frac{\partial v_m}{\partial P}\right)_T
    =
    \frac{v_m^4}{3}
    \left[
    \frac{2}{v_S^4}
    \left(\frac{\partial v_S}{\partial P}\right)_T
    +
    \frac{1}{v_P^4}
    \left(\frac{\partial v_P}{\partial P}\right)_T
    \right].
\end{equation}

The Debye-Gr\"uneisen parameter can therefore be expressed
directly in terms of the longitudinal and transverse
sound velocities and their pressure derivatives:
\begin{equation}\label{gamma_D_acoustic}
    \gamma_D =
    \frac{1}{3}
    + K_T
    \frac{
    \dfrac{2}{v_S^4}
    \left(\dfrac{\partial v_S}{\partial P}\right)_T
    +
    \dfrac{1}{v_P^4}
    \left(\dfrac{\partial v_P}{\partial P}\right)_T
    }{
    \dfrac{2}{v_S^3}+\dfrac{1}{v_P^3}
    }.
\end{equation}

This expression allows us to determine $\gamma_D$
from acoustic measurements performed at different
hydrostatic pressures and constant temperature,
without requiring measurements of the thermal
expansion coefficient or heat capacity.

\subsubsection{The low-temperature regime}

In the low-temperature regime, the difference between
the heat capacities at constant pressure and constant
volume becomes negligible, since
\begin{equation}
    C_P-C_V = TVK_T\alpha_V^2.
\end{equation}
Consequently, we can adopt the approximations
\begin{equation}
    C_P \simeq C_V, \qquad K_S \simeq K_T.
\end{equation}
Within the standard quasi-harmonic Debye approximation,
the thermodynamic and Debye Gr\"uneisen parameters coincide,
\begin{equation}\label{gamma_standard}
    \gamma_{\rm th} = \gamma_D.
\end{equation}

Combining Eqs.~\eqref{gamma_th_acoustic}
and \eqref{gamma_D_pressure}, we therefore obtain
\begin{equation}\label{wynik}
    \frac{\alpha_V M}{N_A c_V^{\rm at}}
    \left(v_P^2-\frac{4}{3}v_S^2\right)
    \simeq
    \frac{1}{3}
    +\frac{K_S}{v_m}
    \left(\frac{\partial v_m}{\partial P}\right)_T,
\end{equation}
where $\alpha_V$, $C_V$, and $K_S$ are given by \eqref{alpha2}, \eqref{cv}, and \eqref{bulk_acoustic}, respectively.

This result opens up the possibility of constraining
the deformation parameter $\theta$ using seismic data
and the pressure dependence of sound velocities.
Since both $\alpha_V$ and $C_V$ are derived theoretically
within our model, combining these predictions with
experimental data for a given material allows us to
investigate and constrain the effects of Snyder or GUP backgrounds.
Furthermore, the mass density $\rho$ can be determined
independently of the underlying theory of gravity using
muography, as demonstrated in \cite{matsushima2024joint,Wojnar:2026jqd}.

An alternative experimental approach would be to investigate whether it is possible to directly test the predicted corrections to the thermal expansion coefficient and the additional ($T^4$) contribution to the heat capacity. In particular, the sub-kelvin measurements of the thermal expansion coefficient of silicon reported in \cite{roset2026sub}, performed using an ultra-stable Fabry-P\'erot cavity, provide a promising experimental framework for investigating deviations from the standard Debye model. Comparing our theoretical predictions with such high-precision measurements could therefore offer an independent means of constraining the noncommutativity parameter $\theta$.

\section{Discussion and conclusions}

In this work, we have extended the Debye model of crystalline 
solids to the framework of Snyder noncommutativity (whose quantum phase space corresponds to the quadratic GUP). 
Starting from the modified quantum  oscillator spectrum, 
we have derived, by using the Debye model, the leading-order corrections to the partition 
function, internal energy, and heat capacity at a constant volume. 
We have further investigated the temperature dependence of these 
corrections and, within the quasi-harmonic approximation and using Mie-Gr\"uneisen-Debye model, 
established their implications for the thermal expansion of solids.

Although the vibrational degrees of freedom of the crystal are described by three spatial polarizations, we employ the one-dimensional Snyder (GUP) oscillator spectrum for each normal mode. This prescription is consistent with the standard representation of lattice vibrations as a collection of independent quantum oscillators within the harmonic approximation.

It is instructive to compare this approach with the exact solution of the isotropic 3D harmonic oscillator in a modified phase space obtained in \cite{chang2002exact}. In general, the 3D spectrum differs from the sum of three independent 1D spectra, since it contains an additional dependence on the angular-momentum quantum number \(\ell\). 
Nevertheless, one can show that for the Snyder model\footnote{corresponding to \(\beta=0\) and \(\beta'=\theta\) in the notation of Ref. \cite{chang2002exact}}, the first-order thermodynamic internal energy of the isotropic 3D oscillator coincides with the sum of the internal energies of three independent 1D deformed oscillators with the same frequency and deformation parameter. This equivalence follows after summing over the angular-momentum quantum numbers and their corresponding degeneracies in the partition function. This holds to the first order in the deformation parameter which we considered in this paper.

Consequently, within the isotropic Debye approximation and under the assumption that the Snyder noncommutative background acts independently on the normal-mode degrees of freedom, the 1D formulation employed here reproduces the first-order thermodynamic correction which could be obtained from the 3D oscillator. The conventional Debye density of states can therefore be used without an additional polarization multiplicity or an additional correction arising solely from the 3D structure of the oscillator spectrum.\\

An important outcome of our analysis and the main result of this paper is that the microscopic 
modification of the canonical commutation relations translates 
into modifications of macroscopic thermodynamic observables. 
In contrast to the Einstein model, the Debye approach incorporates 
the collective nature of lattice vibrations and allows us to 
investigate the contribution of the full phonon frequency spectrum 
to the deformation-induced effects.

The result obtained in Eq.~\eqref{wynik} opens up another possibility 
for testing Snyder noncommutative geometry in solid-state systems, 
following the experimental strategy recently proposed in 
Ref.~\cite{Wojnar:2026jqd}. The underlying idea is to combine 
seismic wave measurements with cosmic-ray muon tomography 
(muography) to determine the elastic properties of crystalline 
materials without relying on conventional pressure measurements.

This is particularly relevant in the context of testing gravity 
and quantum gravity phenomenology, since conventional methods 
for determining elastic and thermodynamic properties often rely 
on auxiliary quantities whose experimental determination may 
implicitly depend on the assumed theory of gravity. In particular, 
pressure, which plays a central role in the determination of the 
bulk modulus and the thermal response of solids, may be inferred 
or calibrated through gravitationally dependent procedures. 
Similarly, conventional density measurements frequently rely on 
weighing or buoyancy. Therefore, the effects one aims to 
constrain may already be partially incorporated into the 
experimental input, introducing a potential model-dependent bias.

An alternative approach is provided by combining muography 
with acoustic measurements. For an isotropic elastic medium, 
the adiabatic bulk modulus can be expressed as
\begin{equation}
    K_S = \rho \left(v_P^2-\frac{4}{3}v_S^2\right),
\end{equation}
where $v_P$ and $v_S$ are the longitudinal and transverse 
wave velocities, respectively, and $\rho$ is the mass density. 
While the former quantities can be obtained from ultrasonic 
measurements, the latter can be independently inferred from 
the attenuation of cosmic-ray muons passing through the material. 
Since muon energy loss in matter is predominantly governed by 
electromagnetic interactions, this approach does not require 
a gravitationally calibrated determination of the density.

Such a combined experimental setup would therefore provide 
an independent route to testing the Snyder (or GUP) induced corrections 
derived in the present work. In particular, systematic 
measurements performed at different temperatures could exploit 
the characteristic temperature dependence of these corrections, 
potentially allowing one to distinguish them from conventional 
thermoelastic contributions and to place complementary 
constraints on the noncommutativity parameter.

Moreover, the possible direct experiments of the thermal expansion coefficient, such as in \cite{roset2026sub} should be explored as they
could provide a new avenue for the low-temperature tests for 
the predicted corrections to the thermal expansion coefficient.

Our results establish a quantitative connection between 
noncommutative geometry and experimentally accessible thermal 
properties of crystalline materials. In particular, heat capacity 
and thermal expansion emerge as complementary observables for 
constraining departures from standard quantum mechanics, providing 
a theoretical basis for low-energy laboratory tests of 
quantum gravity phenomenology using solid-state systems.

\section*{Acknowledgements}
This article is based upon work from COST Action FuSe CA24101 and COST Action BridgeQG CA23130, supported by COST (European Cooperation in Science and Technology).\\
AP acknowledges the support of the Polish NCN grant
2022/45/B/ST2/01067.\\
Part of this work was conducted while AP was visiting the Institute for Theoretical Physics at the University of Wroc\l aw. A.P. would like to thank for the hospitality.

\appendix
\section{Snyder model}\label{app:Snyder}
The Snyder model was the first proposition of noncommutative Lorentz invariant space-time \cite{snyder1947quantized}. Here, we consider it in the non-relativistic version and in 1 dimension. The commutation relations between the position $\hat{x}$ and
momentum $\hat{p}$ operators are described by:
\begin{equation}\label{xp}
\left[ \hat{x},\hat{p}\right] =i\hbar \left( 1+\theta \hat{p}^{2}\right),\quad\mbox{where}\quad     \theta=\zeta(3\xi-\frac{1}{2})
\end{equation}
includes the noncommutativity parameter $\zeta$ 
of dimension [$\frac{L^{2}}{\hbar ^{2}}]$ that sets the scale of the modification. In the quantum gravity context $L$ - length is usually associated with the Planck length $L_{P}$ but it could be considered as length of any order just below currently measurable size  $\sim 10^{-19}$ m and interpreted as an extension of QM. The parameter $\xi$ encodes possible various realizations of the Snyder model (e.g. $\xi=0;\, 1/2; \, 1/6$)  \cite{Battisti:2010sr}
\cite{Pachol:2023tqa}. In
\eqref{xp} 
the noncommutative (Snyder) background induces the modifications of the Heisenberg canonical commutation relations. We consider the first order of
modifications in noncommutativity parameter $\zeta$, al this allows to investigate different realizations of the Snyder model \cite{Battisti:2010sr}, where for different values of
parameter $\xi $ we can recover various forms of these commutation
relations commonly used in the literature, for example:\\
\textbullet $\qquad\xi=\frac{1}{2}$ (i.e. $\theta =\zeta$) reduces
to the original Snyder realization \\
\textbullet $\qquad\xi=0$ (i.e. $\theta =-\frac{1}{2}\zeta$) is related to the "Maggiore realization" (in a compact form expressed as a square-root).\\
\textbullet $\qquad\xi=\frac{1}{6}$ (i.e. $\theta = 0$) Weyl realization which introduces no modification to \eqref{xp}. 

The underformed limit of \eqref{xp} (the usual quantum theory) is recovered for $\zeta\to 0$, i.e. $\theta\to 0$.

It is worth to point out that similar relation as in \eqref{xp} is often considered in purely phenomenological models, such as Generalized Uncertainty Principle (GUP) see e.g. \cite{Bosso:2023aht} for a recent overview of various approaches. In this context, the first type of realization ($\xi=1/2$), leads to the standard quadratic GUP (QGUP) relations, while the second one ($\xi=0$) is related to the so-called higher order (or square-root) type GUP, see e.g.  \cite{Maggiore:1993zu,Segreto:2022clx}. \\

The Heisenberg algebra generated by $\hat{x}$ and $p$ obeying the commutation relation \eqref{xp}
can be represented on momentum space wave functions $\phi(p)$ with $\hat{x}$ and $p$ acting as operators \cite{chang2002effect,chang2002exact}:
\begin{equation}\label{x-op}
\hat{x}\phi(p)=i\hbar\left( \left( 1+\theta p^2\right) 
\frac{\partial }{\partial p_{i}}+\gamma p_{i}\right) \phi(p),
\end{equation}
\begin{equation}
p\phi(p)=p\phi(p) 
\end{equation}
on the dense domain of functions decaying faster than any power, where $\gamma$ (of dimension $\left[\frac{L^2}{\hbar^2}\right]$) is an arbitrary constant, which does not enter the commutation
relations (\ref{xp}), but affects the definition of the scalar product in momentum space. 
One can check explicitly that this representation obeys the commutation relation (\ref{xp}). More details and properties of this model as well as its full 3D noncommutative structure is considered in \cite{Pachol:2023tqa}. 

\section{Bounds on $A(\omega)$}\label{app:bounds}
 We recall that $A=\frac{1}{2}\mu\hbar\omega\theta$ is linear in $\zeta$ - noncommutativity parameter $ \theta=\zeta(3\xi-\frac{1}{2})$
($\theta$ includes $\zeta$) and $\mu$ is the mass of the oscillator and $\omega$ its frequency. 
For the series convergence considered in Sec. II we need: $A>-\frac{1}{2}$.


Here, additionally, we constrain  \eqref{quantum_number} as positive quantum number leading to:
\begin{equation}\label{Aquantum_number}
   A<\frac
   {\left(e^{\beta\hbar\omega}-1\right)^2}
   {2\beta\hbar\omega e^{\beta\hbar\omega} \left(e^{\beta\hbar\omega}+1\right)} 
\end{equation}
\begin{equation}
A<
\begin{cases}
\begin{matrix}
\frac{x}{4}=\frac{\beta\hbar\omega}{4} \qquad \text{ if }\hbar\omega<< k_B T \\[6pt]
\frac{1}{2x}=\frac{1}{2\beta\hbar\omega}\qquad\text{ if } \hbar\omega>> k_B T.
\end{matrix}
\end{cases}
\end{equation}
We notice that the bounds for $A$ from both, the partition function and the quantum number, only differ by a constant.

These conditions can be used to obtain the constraints on the NC parameter $\zeta$. 

We consider an aluminium crystal and use the experimental data (seismic + muon) provided in \cite{matsushima2024joint}, the Debye temp is $T_D=396\pm6$K \cite{Wojnar:2026jqd}. Therefore, the energy of a quantum is $\hbar\omega = k_B T_D =
\hbar\omega_D
= (0.03413 \pm 0.00052)\,\mathrm{eV}
= (5.47 \pm 0.08)\times 10^{-21}\,\mathrm{J}
$

For the effective mass of the oscillator we take $
m_{\mathrm{eff}} \approx m_{\mathrm{Al}}
= 4.48\times10^{-26}\,\mathrm{kg}.$

\begin{figure}[ht]
     \includegraphics[scale=0.45]{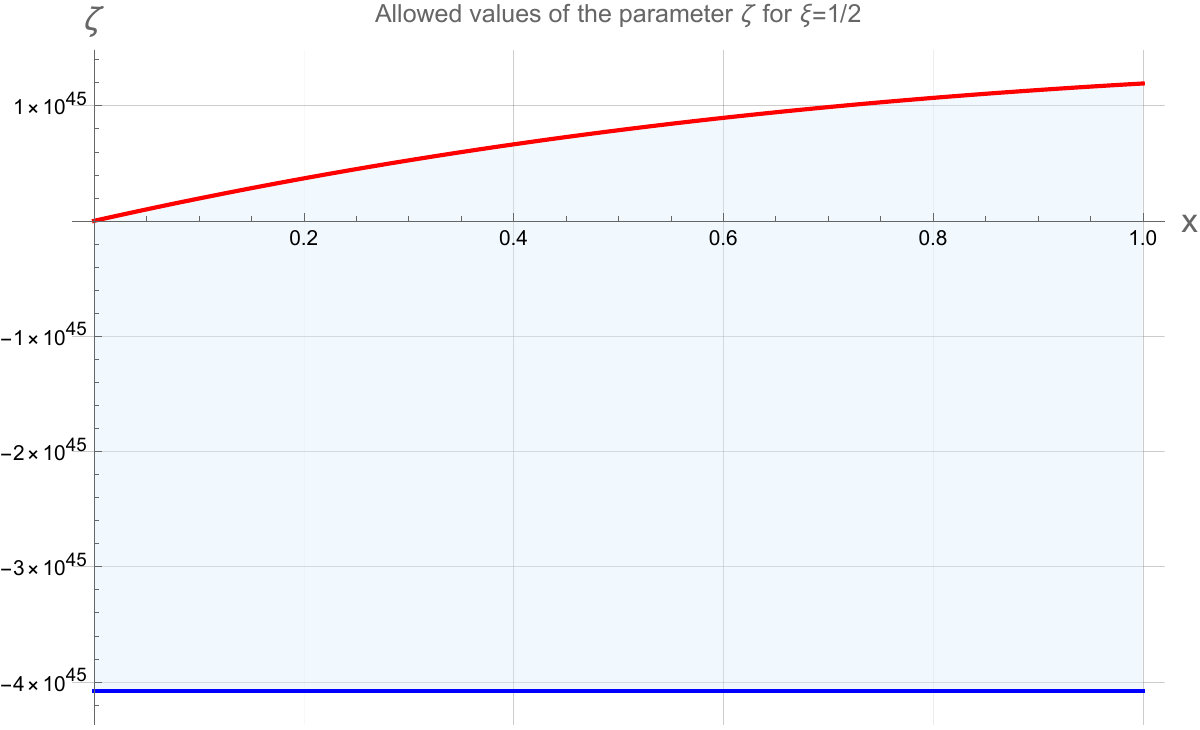}
     \caption{\small{Allowed values of the parameter $\zeta$ in different temperature range ($x=\frac{\hbar\omega}{k_B T}$) with $A>-\frac{1}{2}$ and for which \eqref{sum} and \eqref{quantum_number} are always positive (shaded regions) for the case $\xi=\frac{1}{2}$. Here, as before, $\mu=4.48\times10^{-26}\,\mathrm{kg}$ for aluminium and we took $(5.47 \pm 0.08)\times 10^{-21}\,\mathrm{J}$ for a phonon energy.}}
     \label{dozwolone1}
\end{figure}

\begin{figure}[ht]
     \includegraphics[scale=0.45]{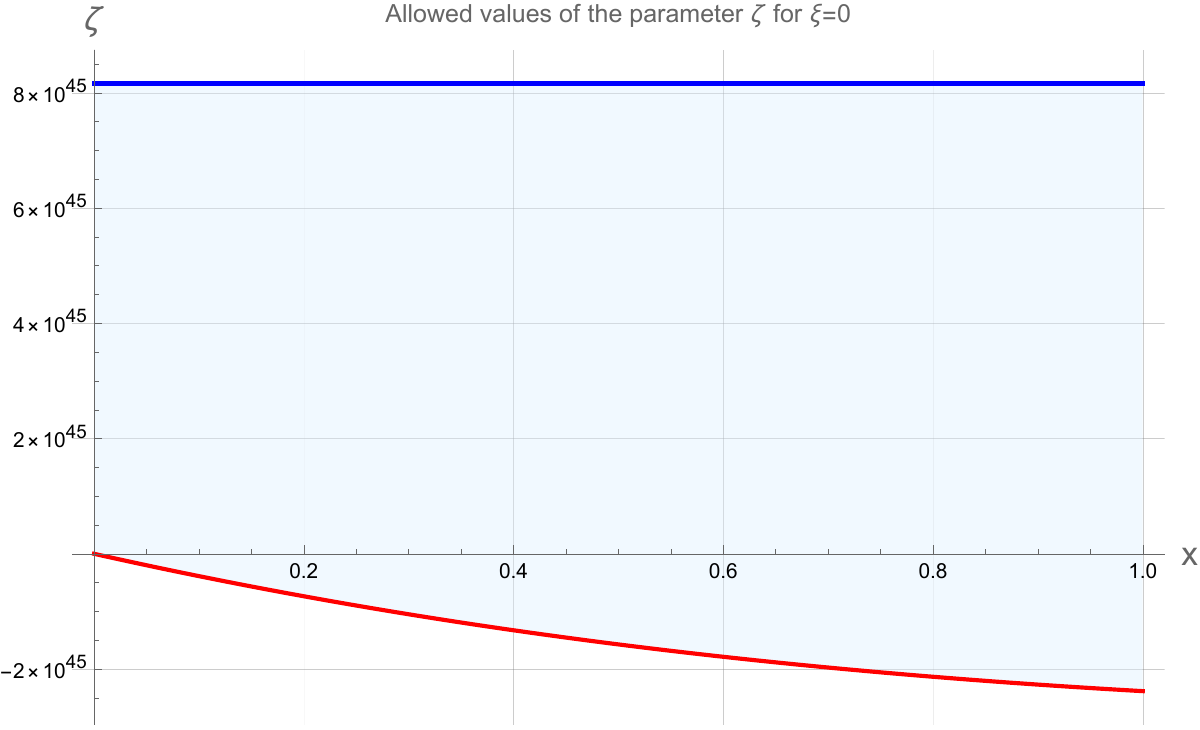}
     \caption{\small{Allowed values of the parameter $\zeta$ in different temperature range ($x=\frac{\hbar\omega}{k_B T}$) with $A>-\frac{1}{2}$ and for which \eqref{sum} and \eqref{quantum_number} are always positive (shaded regions) for the case $\xi=0$. Here, as before, $\mu=4.48\times10^{-26}\,\mathrm{kg}$ for aluminium and we took $(5.47 \pm 0.08)\times 10^{-21}\,\mathrm{J}$ for a phonon energy.}}
     \label{dozwolone2}
\end{figure}

\bibliographystyle{apsrev4-1}
\bibliography{biblio}

\end{document}